\documentclass[manuscript,screen,nonacm]{acmart}
\usepackage{tabularx}

\usepackage[T1]{fontenc}
\usepackage{amsmath}
\usepackage{graphicx}
\usepackage{booktabs}
\usepackage{multirow}
\usepackage{array}
\usepackage{url}
\usepackage{tikz}
\usetikzlibrary{positioning,fit,calc,arrows.meta,backgrounds,shapes.geometric}
\usepackage{pgfplots}
\pgfplotsset{compat=1.17}
\usepgfplotslibrary{groupplots}

\usepackage{ourmacros}

\AtBeginDocument{%
  \setlength{\parfillskip}{0pt plus 0.8\textwidth}%
  \clubpenalties 3 10000 10000 1000
  \widowpenalties 3 10000 10000 0
  \lefthyphenmin=3
  \raggedbottom}

\setcopyright{none}

\begin{document}

\title{From Selection to Synthesis: LLM-Guided Tuning of MPI Collectives}
\author{Sascha Hunold}
\orcid{0000-0002-5280-3855}
\email{sascha.hunold@tuwien.ac.at}
\affiliation{%
  \institution{TU Wien}
  \department{Faculty of Informatics, Research Unit Parallel Computing}
  \city{Vienna}
  \country{Austria}}

\begin{abstract}
MPI libraries provide several algorithms for each collective operation.
Autotuning selects among them according to the message size, number of
processes, and target machine. LLM coding agents offer another possibility:
constructing machine-specific implementations that change how established
algorithms combine node-local data movement and inter-node communication,
rather than selecting among the library's existing implementations.

We investigate whether an agent can synthesize faster
implementations for a target machine. Under human guidance and a fixed
benchmark, the agent constructs, validates, and measures nine collectives,
starting with \allreduce, \bcast, and \alltoall. We deliberately use one
small and one large message size per collective to examine latency- and
bandwidth-dominated behavior. We compare the implementations, called \syncoll, with the
MPI library's default, its best tested configuration, and the \pgmpi
guideline implementations. The latter provide established collective
decompositions beyond the library's algorithms. We trace design
decisions for the three initial collectives and examine remaining costs
through a model-guided \allreduce search.

On a 32-node cluster, \syncoll outperforms the default, the best tested
library configurations, and the guideline decompositions at all 18 target
cases. Against the strongest baseline, the
speedups range from 1.16$\times$ to 17.28$\times$, and large-message
\allreduce achieves 3.96$\times$. On LUMI's
CPU partition, the large-message \allreduce and \bcast designs carry over and
remain faster than the library's default up to 128 nodes. Two small-message
implementations required redesign, and untuned sizes revealed a
regression in \bcast. These results demonstrate synthesis beyond library
configuration at the chosen targets, but transfer to
another machine requires reevaluation.
\end{abstract}


\maketitle

\section{Introduction}

Collective operations such as \allreduce, \bcast, and \alltoall
dominate the communication time of many scientific codes and of data-parallel
training. MPI libraries such as \ompi~\cite{GabrielEtAl04} provide several
algorithms for each collective (for example, recursive doubling, the ring, and
Rabenseifner's reduce-scatter/allgather scheme for
\allreduce~\cite{ThakurRG05,Rabenseifner04,PatarasukY09}) and select one at run
time with decision rules derived from benchmarks on reference
systems~\cite{PjesivacGrbovicEtAl07}. Whether the selected algorithm is fastest
on a given machine is an empirical question. Performance guidelines allow
us to identify performance problems without first finding the fastest
algorithm. For example, a collective should not be slower than a
\emph{mock-up} that implements the same operation using other
collectives~\cite{TraffGT10}.
Checking such guidelines automatically and using them for
tuning~\cite{HunoldTL26} showed that default algorithm choices are often far from
the best available ones.

For a given message size and communicator size, collective tuning aims to
find an algorithm and configuration that perform well on the target machine.
Existing approaches select among the implementations available in the MPI
library~\cite{PjesivacGrbovicEtAl07,FarajYL06,HunoldBBK20,HunoldS22}.
Machine-learning models, for example, learn which algorithm and configuration
to use for these parameters~\cite{HunoldBBK20,HunoldS22}. The algorithmic templates and the
parameters exposed by the library remain fixed. The tuning method selects
and configures these implementations for the target machine.

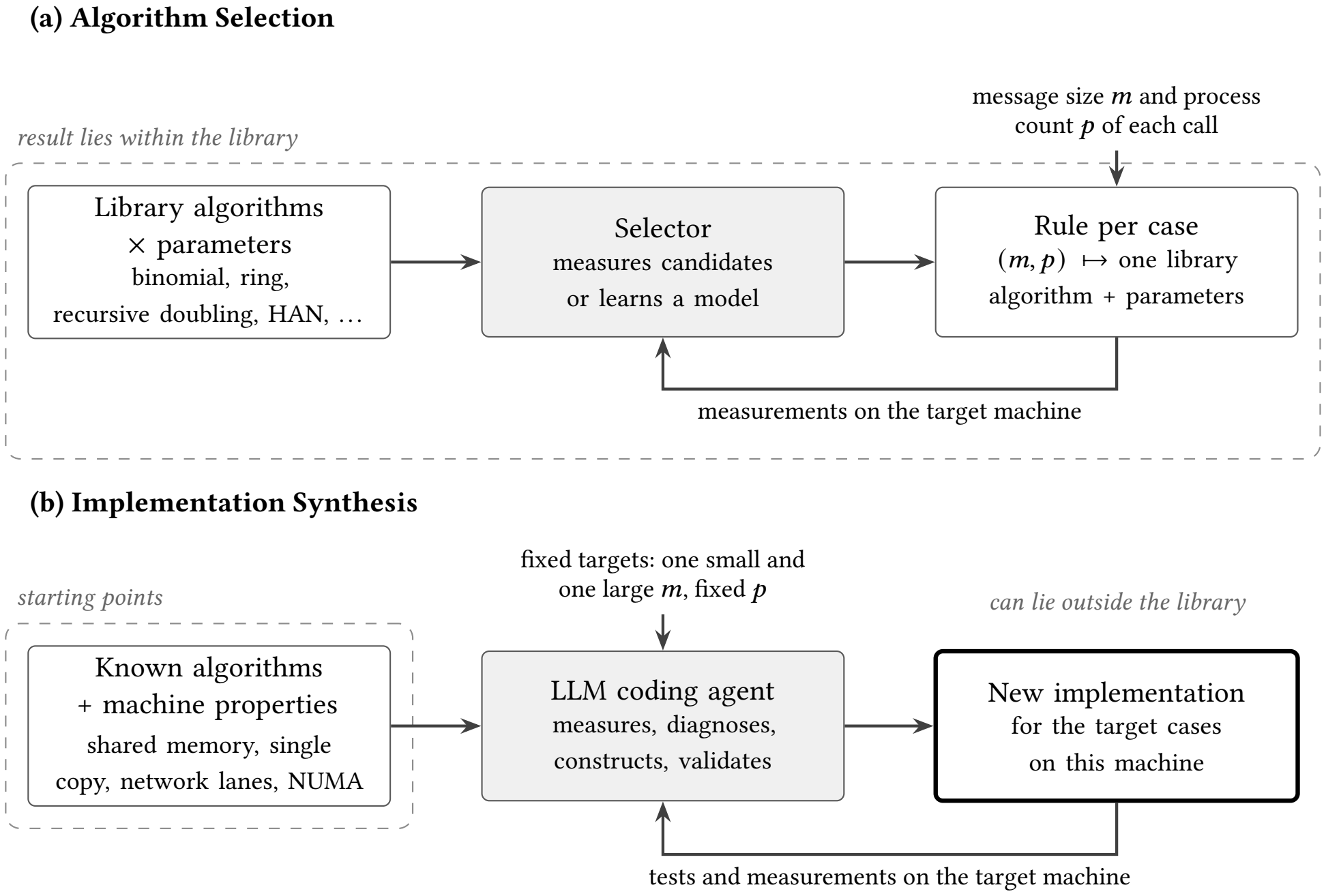
\begin{figure*}[t]
\centering
\begin{tikzpicture}[
  font=\small,
  box/.style={draw=black!65, rounded corners=2pt, align=center,
    text width=3.3cm, minimum height=1.45cm, inner sep=3pt, fill=white},
  model/.style={box, fill=black!6},
  new/.style={box, draw=black, very thick},
  flow/.style={-{Stealth[length=2mm]}, thick, draw=black!75},
  note/.style={align=center, font=\footnotesize},
  heading/.style={anchor=west, font=\small\bfseries},
  region/.style={draw=black!45, dashed, rounded corners=4pt, inner sep=6pt},
  regionlabel/.style={font=\footnotesize\itshape, text=black!60}
]
\node[heading] at (-1.85,2.35) {(a) Algorithm Selection};
\node[box] (a-space) at (0,0)
  {Library algorithms\\$\times$ parameters\\[1pt]
   {\footnotesize binomial, ring,\\recursive doubling, \han, \dots}};
\node[model] (a-search) at (4.4,0)
  {Selector\\[1pt]{\footnotesize measures candidates\\or learns a model}};
\node[box] (a-result) at (8.8,0)
  {Rule per case\\[1pt]{\footnotesize $(m,p)\mapsto$ one library\\algorithm + parameters}};
\node[note] (a-query) at (8.8,1.45) {message size $m$ and process\\count $p$ of each call};
\draw[flow] (a-space) -- (a-search);
\draw[flow] (a-search) -- (a-result);
\draw[flow] (a-query) -- (a-result);
\draw[flow] (a-result.south) -- ++(0,-0.5) -|
  node[pos=0.25,below,font=\footnotesize] (a-loop) {measurements on the target machine}
  (a-search.south);
\begin{scope}[on background layer]
  \node[region, fit=(a-space)(a-result)(a-search)(a-loop)] (a-lib) {};
\end{scope}
\node[regionlabel, anchor=south west] at (a-lib.north west) {result lies within the library};

\node[heading] at (-1.85,-2.35) {(b) Implementation Synthesis};
\node[box] (b-space) at (0,-4.5)
  {Known algorithms\\+ machine properties\\[1pt]
   {\footnotesize shared memory, single copy, network lanes, NUMA}};
\node[model] (b-search) at (4.4,-4.5)
  {LLM coding agent\\[1pt]{\footnotesize measures, diagnoses,\\constructs, validates}};
\node[new] (b-result) at (8.8,-4.5)
  {New implementation\\[1pt]{\footnotesize for the target cases\\on this machine}};
\node[note] (b-query) at (4.4,-3.05) {fixed targets: one small and\\one large $m$, fixed $p$};
\draw[flow] (b-space) -- (b-search);
\draw[flow] (b-search) -- (b-result);
\draw[flow] (b-query) -- (b-search);
\draw[flow] (b-result.south) -- ++(0,-0.5) -|
  node[pos=0.25,below,font=\footnotesize] {tests and measurements on the target machine}
  (b-search.south);
\begin{scope}[on background layer]
  \node[region, fit=(b-space)] (b-lib) {};
\end{scope}
\node[regionlabel, anchor=south west] at (b-lib.north west) {starting points};
\node[regionlabel, anchor=south, align=center] at ([yshift=6pt]b-result.north) {can lie outside the library};
\end{tikzpicture}
\caption{Two ways to tune MPI collectives for a target machine. (a) Selection
chooses, for each message size $m$ and process count $p$, one of the
algorithms and parameter settings that the library provides. The selector
measures the candidates or learns a model from measurements. (b) In
synthesis, an LLM coding agent uses known algorithms and properties of the
machine as building blocks. It constructs new implementations for fixed
target cases and validates and measures them on the machine, so the result
can lie outside the algorithms of the library.}
\label{fig:tuning-approaches}

\Description{Two flow diagrams compare algorithm selection and implementation
synthesis. In the first, a selector measures or learns which of the
library's algorithms and parameters to use for each message size and process
count, and the whole process stays within the library. In the second, an LLM
coding agent combines known algorithms with properties of the machine,
constructs a new implementation for fixed target cases, and validates and
measures it on the machine. Only the starting points come from the library;
the result can lie outside it.}

\end{figure*}

The set of available algorithms can also be extended through synthesis.
SCCL~\cite{CaiEtAl21} and TACCL~\cite{ShahEtAl23}, for example,
construct GPU collective algorithms from explicit
topology models and, for TACCL, designer-provided communication sketches.
In this paper, we ask whether an LLM coding agent can combine and
adapt established collective algorithms to synthesize faster implementations
for a specific machine. \figref{fig:tuning-approaches} illustrates the
difference between selection and synthesis. The upper path selects a
library algorithm and its parameters for a given message size and
communicator size. The lower path uses an LLM agent to construct an
implementation for fixed target cases from established algorithms and
machine properties. The agent can change how node-local data movement and
inter-node communication are combined. It validates and measures the
resulting code on the target machine.

We deliberately choose \allreduce, \bcast, and \alltoall as the principal
case studies because they are among the most widely used MPI collective
operations. For each, we choose one small and one large message size to
study latency- and bandwidth-dominated behavior at a fixed process count.
These cases let us examine the potential of synthesis without tuning across
the full message-size range. Extending the approach to unseen message sizes
or communicator sizes raises the additional problems of interpolation and
extrapolation.
We subsequently extend the
study to \allgather, \mpigather, \scatter, \reduce, \rsb, and \scan. Together,
these are the nine blocking collectives with regular arguments for which
the \pgmpi guideline library provides mock-ups.

We use three performance references: the MPI library's default, its best
tested configuration, and the \pgmpi guideline implementations. The latter
provide established collective decompositions built from the library's
operations, including hierarchical and multi-lane implementations. They let
us compare the synthesized code with alternatives beyond the algorithms
exposed by the library's own tuning parameters.

The primary study uses \repro~\cite{HunoldC16} under fixed benchmark
commands on the first machine described in \secref{sec:machines}. The agent was
\claudecode with the model \opus. We defined the task and evaluator
and steered the work at decision points, as described in \secref{sec:llm}. The resulting
implementations, \syncoll (synthesized collectives), are a proof of concept,
not a general-purpose library. They replace selected calls in unmodified
applications through MPI's profiling interface (PMPI), and all other calls
use the original library. The agent then ported
the three initial collectives to LUMI's CPU partition. We also measure the
frozen implementations at untuned sizes to examine their performance beyond
the targets.

On the first machine, \syncoll outperforms all three baselines for all nine
collectives at both target sizes. Against the strongest baseline, the
speedups range from 1.16$\times$ for small-message \rsb to 17.28$\times$ for
large-message \scan. For large-message \allreduce, one of the principal case
studies, the speedup is 3.96$\times$. The contribution is an empirical demonstration that a
human-guided LLM agent can construct machine-specific MPI implementations
beyond the configurations exposed by the tested libraries.
We make the following contributions:
\begin{itemize}
\item \textbf{Machine-specific synthesis from established algorithms.}
We describe how the agent constructed and tested \syncoll under a fixed
task and benchmark.
In \secref{sec:summary}, we distinguish established \allreduce techniques
from their realization in \syncoll. We document the agent's work and our
guidance in \secref{sec:llm}.
\item \textbf{Comparison with library tuning and guideline implementations.}
We compare \syncoll with default \ompi, tuned \ompi, and the \pgmpi
guideline implementations. The case studies in \secref{sec:summary} describe the
implementation changes behind the gains for the three initial collectives.
\item \textbf{Model-guided exploration of \allreduce performance.}
We examine a second \allreduce construction using microbenchmark-based
performance references to guide the search and assess the resulting
implementation. In \secref{sec:roofline}, we compare its design choices
with those of the initial construction.
\item \textbf{Transfer to another machine.}
On LUMI's CPU partition, the large-message \allreduce and \bcast designs
carry over and remain faster than the library's default up to 128 nodes.
Two small-message implementations required redesign. The large \alltoall
uses the default library, and measurements at untuned sizes in
\secref{sec:lumi} reveal a regression in \bcast. These results show where the
implementations transfer and where they need further adaptation.
\end{itemize}

\section{The Tuning Problem}
\label{sec:problem}

We ask the agent to combine and adapt established collective algorithms
into faster implementations for a given machine. In the primary study, we
fix one small and one large message size per collective. We require the
implementations to produce correct results for every input, leave the
application and benchmark unchanged, and outperform the MPI library's
default, its tuned configuration, and every tested guideline mock-up.

\subsection{Machines}
\label{sec:machines}

We use two CPU clusters with contrasting architectures, as summarized in
\tabref{tab:machines}. The first, called \cluster, has 32 cores per
node and two \opa~\cite{BirrittellaEtAl15} network interfaces, one attached
to each socket. The second system is LUMI's CPU partition (CSC, Finland),
which has 128 cores per node, eight NUMA domains, and a single network
interface. We refer to this partition as \lumi throughout the paper. These
differences let us examine which synthesized designs transfer and which
require adaptation.

\begin{table}[t]
\centering
\caption{Hardware and software of the two test machines. They differ in the
three properties that shaped \syncoll: processes per node, NUMA domains, and
network interfaces per node (two rails on \cluster, one on \lumi).}
\label{tab:machines}
\footnotesize
\renewcommand{\arraystretch}{1.1}
\begin{tabular}{@{}l>{\raggedright\arraybackslash}p{2.9cm}>{\raggedright\arraybackslash}p{2.9cm}@{}}
\toprule
 & \cluster & \lumi \\
\midrule
nodes used & 32 (of 36) & 32; 64 and 128 for scaling \\
processes per node & 32 & 128 \\
processors & 2$\times$ Intel Xeon Gold 6130F, 16 cores & 2$\times$ AMD EPYC 7763, 64 cores \\
NUMA domains & 2 & 8 \\
memory & \qty{92}{\gibi\byte} & \qty{256}{\gibi\byte} \\
network & 2$\times$ \opa, \qty{100}{\giga\bit\per\second}, one per socket & 1$\times$ \slingshot-11, \qty{200}{\giga\bit\per\second} \\
MPI library & \ompi~5.0.10 (\psm) & HPE \cray~9.0.1 \\
compiler & gcc~14.2 & CCE~20.0.0 \\
\bottomrule
\end{tabular}
\end{table}

\subsection{Tuning with an LLM Agent}
\label{sec:llm}

We use \emph{\claudecode} (Anthropic), running the model \emph{\opus},
to construct the \syncoll implementations. The agent has shell access to
the \cluster login node and submits experiments through Slurm. We define
the experimental conditions and guide the search. The agent writes the
implementation, validation, and diagnostic code and executes the
experiments.

The agent uses two existing tools to evaluate the implementations.
\repro~\cite{HunoldC16} measures the runtime of MPI collectives and
supports clock synchronization and several process-synchronization
methods. PGchecker~\cite{HunoldTL26} compares a collective with the
\pgmpi mock-ups, which implement the same operation using other MPI
collectives. The agent can therefore check performance consistency
against established decompositions in addition to comparing with the
algorithms available in \ompi. We fix the benchmark commands and require
the agent to leave the application and benchmark unchanged. It can replace
the collective implementation, including its local data movement, network
schedule, and parameters.

The agent uses benchmark results and profiles to identify possible
improvements. It implements each change as a new version and checks
correctness before timing it. It compares candidates with \ompi in
alternating runs and uses parameter sweeps to select settings. To locate
communication bottlenecks, it writes diagnostic programs that measure
bandwidth between process pairs. It retains or discards changes according
to the results. The agent keeps the source code and raw outputs for every
version, so we can link each measurement to the implementation tested.

We intervene at decision points, for example to extend the set of
collectives or to ask for further improvements. We also request additional
comparisons, independent correctness checks, and follow-up measurements.
The case studies in \secref{sec:summary} explain the implementation
decisions that resulted from this interaction.

For the final comparisons, the agent tunes \ompi's algorithm selection
for each collective and message size. It then remeasures default and tuned
\ompi, \syncoll, and the guideline
mock-ups under the conditions described in \secref{sec:setup}.
\tabref{tab:results} reports these measurements rather than the timings
collected during development.

For transfer to \lumi, the agent starts from the final \cluster code.
It collects machine-specific build and launch settings in a profile,
repeats validation and parameter tuning, and revises algorithms where the
measurements indicate a need for changes. \secref{sec:lumi} reports the
resulting implementations and performance.

We conducted the primary search over several sessions across five days.
The agent produced 121 versions across nine collectives, with about
4{,}000 lines of C code. The port to \lumi took two
more days and produced 14 versions of the three initial collectives.

\section{Evaluation}
\label{sec:eval}

We first examine the implementation choices on \cluster, then compare
all nine collectives with default \ompi, tuned \ompi, and guideline
mock-ups. We also analyze the model-guided \allreduce search and evaluate
transfer to LUMI's CPU partition, including measurements at untuned sizes.

\subsection{Experimental Setup}
\label{sec:setup}

\textbf{Platform configuration.} \tabref{tab:machines} summarizes the
hardware and software. On \cluster, \ompi uses \psm for point-to-point
communication within and between nodes. We use a build without XPMEM, and the nodes
have automatic NUMA balancing enabled. All final comparisons use
\psm~12.0.1 on the same 32 nodes. We exclude two nodes with degraded
network links.

For the primary study on \cluster, each collective has a fixed benchmark command:
\repro's \texttt{mpibenchmark}~\cite{HunoldC16} on 32 nodes with 32
processes each, \mpibyte data, \mpibor for reductions, root~0 for rooted
collectives, and two message sizes: \qty{1000}{\byte} and
\qty{100}{\mega\byte} for \allreduce, \bcast, \reduce, and \scan, and
\qty{10}{\byte} and \qty{100}{\kilo\byte} per block, i.e., per process pair,
for \alltoall, \allgather, \mpigather, \scatter, and \rsb.

We compare \syncoll with default and tuned \ompi in repeated pairs of
benchmark runs. Each pair contains one \ompi run and one \syncoll run,
executed in separate jobs. For each pair, we divide the \ompi runtime by
the \syncoll runtime to obtain a speedup. Unless stated otherwise, we
report the smallest of these speedups. The ratio of the median runtimes
shown in the tables can therefore differ from the reported speedup.
\secref{sec:mockups} describes the separate measurements with the
guideline checker.

For large-message \scan, each run of default \ompi contains one
repetition because a single call exceeds the benchmark time budget.
The synchronization method affects small-message
times~\cite{HunoldC18b,SchuchartHB23,SalimiBeniCH24}. On \cluster,
\syncoll was faster than \ompi with both methods we used, although the
size of the speedup depends on the method.

\syncoll sets process binding and memory policy during initialization.
We checked these settings with \ompi alone and observed only a small
reduction in \allreduce runtime. For \bcast and \alltoall,
builds that forwarded calls unchanged to \ompi performed similarly
to plain \ompi.

On \lumi, we reduce the large \alltoall message size to
\qty{10}{\kilo\byte} per process pair and use a \qty{15}{\second} time
budget for this collective. With 4096 processes,
\qty{100}{\kilo\byte} per pair would mean a \qty{410}{\mega\byte} send
buffer per process, more than the guideline checker can allocate. The
baseline is \cray's default.

\textbf{Correctness validation.} We use two test suites: a validation
suite written by the agent and 55 tests from the \mpich test suite.
We selected these tests because they call at least one of the nine
collective operations implemented by \syncoll. The agent-written suite
checks results against \ompi or locally computed expected data. Every
version must pass this suite before timing.
It covers several data types and sizes from \qty{1}{\byte} to
\qty{100}{\mega\byte}, several roots, in-place operation, back-to-back size
changes, sub-communicators, and different but matching data types on
different processes. The final versions passed it on $2\times1$,
$2\times2$, $4\times2$, $4\times8$, and $32\times32$ processes.

As an independent check, the agent ran the selected \mpich tests on 2 and
4 nodes with 1, 2, and 32 processes per node. The \mpich tests exposed a
datatype-handling bug in \mpigather
and \scatter that the agent's own suite had missed. The agent corrected
the implementations before the final measurements. In the final checks,
the agent ran each applicable test with \syncoll and with plain \ompi.
Both gave the same verdict in every case, including the tests that failed.
On \lumi, the agent used the same two suites, with up to
$128\times128$ processes for the agent-written suite and 128 processes per
node for the \mpich tests. On 64 and 128 nodes, it skipped the \alltoall
tests with \qty{100}{\kilo\byte} per pair because they need too much memory.
On 128 nodes, one \alltoall test with mixed data types failed, both with
\syncoll and with \cray alone. \syncoll forwards this message size to
\cray, where the error occurs. The agent timed this version because all
other tests had passed.

\subsection{Synthesized Algorithms and Their Performance Effects}
\label{sec:summary}
\label{sec:ablation}

The tuning process produced separate implementations for the small and
large target message sizes of each of the nine collectives. These
implementations form \syncoll. The agent adapted established algorithms
to the node structure of the target machine. \syncoll handles node-local
data movement directly through shared memory or cross-memory attach (CMA),
bypassing MPI point-to-point transfers. For its final inter-node transfers
on \cluster, \syncoll uses \ompi's point-to-point operations and therefore
the same \psm transport.
For large messages, several processes per node send and receive different
parts of the data concurrently. The implementations divide these messages
into segments so that local processing and network transfers can overlap.

We next describe the best-performing implementations found by the agent
for the target message sizes and explain their main design choices.

\textbf{\allreduce.} For large messages, the agent adapted Rabenseifner's
reduce-scatter/allgather algorithm to use all 32 processes per node for
inter-node communication. The processes first reduce the input vectors
within each node. Each local process handles a different part of the
reduced vector. Processes handling the same part on different nodes then
perform a reduce-scatter followed by an allgather on that part. After these
exchanges, each process holds its part of the global result. Every process
then assembles the complete result from shared buffers on its node.
Socket-aware process placement and a local memory policy limit
cross-socket data movement.
The implementation uses nonblocking point-to-point operations and checks
for completed transfers during local computation. This allows inter-node
exchanges on one segment to overlap with reduction and result copying on
other segments. A version using \ompi's \mpiiallreduce did not achieve
the same overlap.

For small messages, the processes on each node first reduce their inputs
through shared memory. One process per node performs a recursive-multiplying
\allreduce across the 32 nodes in three rounds, using factors
$4\cdot4\cdot2$. It then makes the global result available to the other
processes on its node through shared memory.

\tabref{tab:blocks} lists the established techniques used in both
\allreduce implementations and the agent's choices for \cluster.
For example, Hashmi et al.~\cite{HashmiEtAl18} distribute the local
reduction work among processes on the same node. In their algorithm, each
process reduces a different part of the input vectors.
For \syncoll's small-message implementation, the agent selected
16 processes per node for this work. Each of these processes handles a
part of the vector that fits in one cache line.
For bitwise operations, \syncoll's reducers combine each input as soon
as it becomes available.

\begin{table}[t]
\centering
\caption{Building blocks of \syncoll's \allreduce on \cluster and their
related prior work. Citations support the techniques in the first column.
The last column describes their realization in \syncoll.}
\label{tab:blocks}
\small
\setlength{\tabcolsep}{3pt}

\begin{tabular}{@{}lll@{}}

\toprule
Technique & Prior work & \syncoll realization \\
\midrule
\multicolumn{3}{@{}l}{\textbf{\qty{1}{\kilo\byte}, inside the node}} \\
shared-memory slots and flags & \cite{GrahamS08} & per-process input slots \\
partitioned reduction & \cite{HashmiEtAl18} & 16 reducers, one cache line each \\
readiness-driven reduction & \cite{AlizadehEtAl22} & combine ready inputs for bitwise ops \\
shared-memory result distribution & \cite{GrahamS08} & publish the node result \\
\multicolumn{3}{@{}l}{\textbf{\qty{1}{\kilo\byte}, between nodes}} \\
hierarchical decomposition & \cite{LuoEtAl20} & one leader per node \\
recursive multiplying & \cite{RuefenachtBB17} & factors $4\cdot4\cdot2$, three rounds over 32 nodes \\
receive scheduling & not attributed & post all receives before node reduction ends \\
\midrule
\multicolumn{3}{@{}l}{\textbf{\qty{100}{\mega\byte}, inside the node}} \\
single-copy cross-process reads (CMA) & \cite{Yeoh10,LinuxProcessVM} & \pvmreadv on send buffers \\
socket-local reduction & \cite{PengEtAl23} & reduce-scatter per socket, combine across sockets \\
ordered non-temporal copy-out & \cite{PengEtAl23} & same copy order within each socket \\
binding and local memory policy & \cite{GrahamS08,LinuxNUMA} & socket-local placement \\
\multicolumn{3}{@{}l}{\textbf{\qty{100}{\mega\byte}, between nodes}} \\
multi-lane decomposition & \cite{TraffH20} & 32 lanes, each on $1/32$ of the vector \\
Rabenseifner reduce-scatter/allgather & \cite{Rabenseifner04,ThakurRG05} & hand-written nonblocking realization \\
node/network overlap & \cite{LuoEtAl20} & 16 pipeline segments \\
\bottomrule
\end{tabular}
\end{table}

\textbf{\bcast.} For large messages, the agent combined pipelined chains,
which are also available in \ompi, with message partitioning and direct
node-local data movement. \syncoll uses 32 parallel chains, each connecting
one process on each node and carrying a different part of the message.
It implements these chains with nonblocking point-to-point operations
rather than calling \ompi's chain \bcast. On the root's node, CMA lets
processes read their assigned data directly from the root's buffer.
Processes on each receiving node assemble the complete message from shared
buffers. Each chain carries its part in 128 segments. These keep network
messages below \psm's rendezvous threshold and allow successive transfers
to overlap.
For small messages, one process per node participates in a radix-8 tree
between nodes. After receiving the message into a shared buffer, it makes
the data available to local processes and forwards it to its children in
the tree. Local copying can overlap with these inter-node transfers. The
higher radix reduces the inter-node tree from five rounds to two.

\textbf{\alltoall.} 
For large messages, the agent adapted a pairwise exchange schedule to
\cluster's two socket-local network interfaces. Each step assigns one
send partner and one receive partner to every process. Both partners are
on other nodes and occupy the same socket position as the local process.
Each process also sends
blocks on behalf of a process on its node's other socket. It reads these
blocks directly from the other process's send buffer using CMA. This
keeps cross-socket data movement within the source node. The implementation
keeps eight steps in flight with nonblocking sends and receives. CMA also
handles transfers between processes on the same node.

The bandwidth measurements motivated this schedule. In a probe with all
32 nodes exchanging simultaneously in fixed node pairs, the agent measured
\qty{18.5}{\giga\byte\per\second} per node and direction between
same-socket network partners, but only \qty{6.2}{\giga\byte\per\second}
between opposite-socket partners. We requested an independent test, which
located the penalty in the network fabric rather than cross-socket memory
access.

For small messages, processes copy their outgoing blocks into shared-memory
buffers grouped by destination node. Different local processes handle the
exchanges with different nodes, sending one aggregated message per node
pair. On receipt, they reorder the blocks in shared memory so that each
local process can copy its data into its receive buffer.

\textbf{Additional collectives.} For completeness, we extended the study
to \reduce, \allgather, \mpigather, \scatter, \rsb, and \scan.
We tuned and tested these six collectives with the same procedure at their
two target message sizes. \tabref{tab:results} reports the final
comparisons for all nine collectives.

\subsection{Against Tuned \ompi}
\label{sec:ompituned}

To distinguish synthesis gains from gains available through library tuning,
we also compare with the best tested configuration of \ompi for each case.
The agent measured 102 configurations of \ompi's own algorithms
(3 to 30 per collective), set only through MCA parameters: the variants of the \han component and every
algorithm of the tuned component, for segmented algorithms with segments of
\qty{16}{\kilo\byte}, \qty{128}{\kilo\byte}, and \qty{1}{\mega\byte}. Note that \han outranks the tuned component, so
\ompi's default uses \han for \allreduce, \bcast, \allgather, \mpigather,
\scatter, and \reduce. Each configuration was evaluated in one benchmark
run, using the median reported by \repro over the collective calls.
We then compared the selected \ompi configuration for each message size
with \syncoll using three benchmark runs per implementation. Each
comparison used two separate jobs, and we reversed the execution order
between comparisons.

Some configurations in \tabref{tab:results} use \ompi's hierarchical
component \han (Hierarchical AutotuNed collectives)~\cite{LuoEtAl20}.
The \texttt{simple} variants combine node-local and inter-node collectives
without HAN's task scheduling. The \texttt{intra} variants use task scheduling
for the hierarchical phases. Despite its name, \texttt{intra} is not restricted
to communication within a node. For \reduce, \texttt{reproducible} selects
a fallback to another component, preferring \texttt{tuned}, then \texttt{basic},
rather than a hierarchical reduction. We retain these Open MPI selector
names in the table.

The ``time'' columns under ``default \ompi'' and ``tuned \ompi'' in
\tabref{tab:results} show the effect of library tuning. Tuning reduces the
large-message \scan time from about \qty{58.5}{\second} to
\qty{1.97}{\second}, and the large-message \allreduce time from
\qty{394.1}{\milli\second} to \qty{227.5}{\milli\second}.

To assess the gains beyond library tuning, we compare \syncoll with the
faster of the tuned \ompi configuration and the best guideline mock-up
for each case. \secref{sec:mockups} describes the mock-ups.
\tabref{tab:results} shows the faster of tuned \ompi and the best
guideline mock-up in bold. We report all speedups against this reference.
For example, \syncoll is 3.96$\times$ faster for
large-message \allreduce and 17.28$\times$ faster for large-message
\scan. \syncoll outperforms the stronger reference in all 18 tested cases.
The smallest speedup is 1.16$\times$. Across these cases, the unweighted
geometric mean speedup is 2.55$\times$.

\begin{table*}[t]
\centering
\caption{\cluster: \syncoll against tuned \ompi (best tested configuration for this case,
medians of three alternating pairs under the benchmark command) and against
the best guideline mock-up (guideline checker with the benchmark's
synchronization, better median of two runs), all on the same 32 nodes. The
faster of the tuned-library and mock-up competitors is in bold. Default
\ompi times are medians of three separate runs and provide context only.
The time and speedup of \syncoll come from
the comparison with this competitor. For tuned \ompi, the reported speedup
is the minimum over the alternating pairs.}
\label{tab:results}
\footnotesize
\setlength{\tabcolsep}{3pt}

\begin{tabularx}{\linewidth}{@{}llr>{\raggedright\arraybackslash}Xrlrrr@{}}

\toprule
 & & \shortstack{default\\\ompi} & \multicolumn{2}{c}{tuned \ompi} & \multicolumn{2}{c}{best mock-up} & & \\
\cmidrule(lr){3-3}\cmidrule(lr){4-5}\cmidrule(lr){6-7}
collective & size & time & configuration & time & mock-up & time & \syncoll & speedup \\
\midrule
\multirow{2}{*}{\allreduce} & \qty{1}{\kilo\byte} & \qty{56.0}{\micro\second} & \han, simple & \qty{41.9}{\micro\second} & \textbf{RSB+AG} & \textbf{\qty{38.2}{\micro\second}} & \qty{28.4}{\micro\second} & 1.34$\times$ \\
 & \qty{100}{\mega\byte} & \qty{394.1}{\milli\second} & \textbf{segmented ring, \qty{128}{\kilo\byte}} & \textbf{\qty{227.5}{\milli\second}} & lane & \qty{313.1}{\milli\second} & \qty{57.3}{\milli\second} & 3.96$\times$ \\
\midrule
\multirow{2}{*}{\bcast} & \qty{1}{\kilo\byte} & \qty{20.9}{\micro\second} & \han, simple & \qty{20.8}{\micro\second} & \textbf{hier} & \textbf{\qty{19.0}{\micro\second}} & \qty{13.0}{\micro\second} & 1.46$\times$ \\
 & \qty{100}{\mega\byte} & \qty{127.1}{\milli\second} & \textbf{k-nomial, \qty{1}{\mega\byte}} & \textbf{\qty{78.1}{\milli\second}} & lane & \qty{111.8}{\milli\second} & \qty{34.3}{\milli\second} & 2.26$\times$ \\
\midrule
\multirow{2}{*}{\alltoall} & \qty{10}{\byte} & \qty{212.4}{\micro\second} & default & \qty{212.1}{\micro\second} & \textbf{lane} & \textbf{\qty{191.7}{\micro\second}} & \qty{108.8}{\micro\second} & 1.76$\times$ \\
 & \qty{100}{\kilo\byte} & \qty{414.3}{\milli\second} & \textbf{default} & \textbf{\qty{397.5}{\milli\second}} & Alltoallv & \qty{473.4}{\milli\second} & \qty{156.0}{\milli\second} & 2.55$\times$ \\
\midrule
\multirow{2}{*}{\allgather} & \qty{10}{\byte} & \qty{49.2}{\micro\second} & default & \qty{49.5}{\micro\second} & \textbf{lane} & \textbf{\qty{38.4}{\micro\second}} & \qty{28.3}{\micro\second} & 1.36$\times$ \\
 & \qty{100}{\kilo\byte} & \qty{120.2}{\milli\second} & \textbf{neighbor exchange} & \textbf{\qty{81.9}{\milli\second}} & Allgatherv & \qty{82.5}{\milli\second} & \qty{37.1}{\milli\second} & 2.17$\times$ \\
\midrule
\multirow{2}{*}{\mpigather} & \qty{10}{\byte} & \qty{15.5}{\micro\second} & \textbf{default} & \textbf{\qty{15.4}{\micro\second}} & hier & \qty{20.1}{\micro\second} & \qty{10.7}{\micro\second} & 1.42$\times$ \\
 & \qty{100}{\kilo\byte} & \qty{23.8}{\milli\second} & \textbf{binomial} & \textbf{\qty{23.4}{\milli\second}} & hier & \qty{25.7}{\milli\second} & \qty{5.20}{\milli\second} & 4.39$\times$ \\
\midrule
\multirow{2}{*}{\scatter} & \qty{10}{\byte} & \qty{18.8}{\micro\second} & \han, simple & \qty{18.5}{\micro\second} & \textbf{hier} & \textbf{\qty{16.1}{\micro\second}} & \qty{12.1}{\micro\second} & 1.33$\times$ \\
 & \qty{100}{\kilo\byte} & \qty{11.2}{\milli\second} & \han, intra & \qty{11.3}{\milli\second} & \textbf{hier} & \textbf{\qty{10.8}{\milli\second}} & \qty{4.38}{\milli\second} & 2.46$\times$ \\
\midrule
\multirow{2}{*}{\reduce} & \qty{1}{\kilo\byte} & \qty{37.5}{\micro\second} & \textbf{\han, reproducible} & \textbf{\qty{18.2}{\micro\second}} & hier & \qty{22.3}{\micro\second} & \qty{15.1}{\micro\second} & 1.20$\times$ \\
 & \qty{100}{\mega\byte} & \qty{228.7}{\milli\second} & \textbf{in-order binary, \qty{1}{\mega\byte}} & \textbf{\qty{188.5}{\milli\second}} & RS+Gatherv & \qty{293.2}{\milli\second} & \qty{30.3}{\milli\second} & 6.20$\times$ \\
\midrule
\multirow{2}{*}{\rsb} & \qty{10}{\byte} & \qty{81.7}{\micro\second} & default & \qty{82.1}{\micro\second} & \textbf{RS} & \textbf{\qty{38.5}{\micro\second}} & \qty{33.2}{\micro\second} & 1.16$\times$ \\
 & \qty{100}{\kilo\byte} & \qty{257.8}{\milli\second} & recursive halving & \qty{251.0}{\milli\second} & \textbf{Reduce+Scatter} & \textbf{\qty{225.1}{\milli\second}} & \qty{24.1}{\milli\second} & 9.34$\times$ \\
\midrule
\multirow{2}{*}{\scan} & \qty{1}{\kilo\byte} & \qty{3.707}{\milli\second} & recursive doubling & \qty{142.5}{\micro\second} & \textbf{hier} & \textbf{\qty{118.9}{\micro\second}} & \qty{38.3}{\micro\second} & 3.11$\times$ \\
 & \qty{100}{\mega\byte} & \qty{58.54}{\second} & \textbf{recursive doubling} & \textbf{\qty{1.97}{\second}} & lane & \qty{2.32}{\second} & \qty{112.3}{\milli\second} & 17.28$\times$ \\
\bottomrule
\end{tabularx}
\end{table*}

\subsection{Against the Performance-Guideline Mock-Ups}
\label{sec:mockups}

A performance guideline states that a collective should not be slower than
a \emph{mock-up}, which implements the same operation using other MPI
collectives~\cite{TraffGT10}. A mock-up that outperforms the library's
default reveals a violation. We use PGMPITuneLib~\cite{HunoldTL26} to check
\ompi's default algorithms and compare \syncoll with alternative
implementations at the target message sizes.

For the collective-specific mock-ups, a name A+B denotes collective A followed by
collective B. For example, RSB+AG denotes \rsb followed by \allgather.
RS denotes \mpireducescatter. The rooted mock-ups use rank~0 as intermediate
root, and the mock-ups combine zero buffers with bitwise OR. They call the
original \ompi collectives, not \syncoll's accelerated implementations.

PGMPITuneLib also includes additional algorithms, such as the lane and
hierarchical collectives~\cite{TraffH20}. These use node communicators,
which group the processes on one node, and \emph{lane} communicators,
which group processes with the same node-local rank across nodes.
\begin{itemize}
\item \textbf{lane}: these algorithms distribute the data among local
processes and perform inter-node collectives concurrently on multiple
lanes. For \allreduce, a node-local reduce-scatter reduces and partitions
the input vectors. Each lane performs an \allreduce on its part, and a
node-local \allgather assembles the complete~result.
\item \textbf{hier}: these algorithms use one process per node for
inter-node communication and node-local collectives to combine or
distribute the data. For \allreduce, this means a node-local \reduce,
an \allreduce among node leaders, and a node-local \bcast.
\end{itemize}

\textbf{Results.} On \cluster, \syncoll is faster than the best tested
mock-up in all 18 cases. For example, large-message \scan is
20.6$\times$ faster than its lane mock-up. \tabref{tab:results} lists the
best mock-up for each case. Most are lane or hierarchical implementations.

To identify guideline violations, we compare \ompi's default with the
mock-ups measured in the same run, without \syncoll. For eight of the nine
collectives, a mock-up is faster than the default at one or both target
sizes and therefore reveals a violation. For \mpigather and \scatter, the
difference is only \qty{1}{\percent} and \qty{3}{\percent}. For \alltoall,
no mock-up was faster in this run. For \reduce at \qty{1}{\kilo\byte}, the
hierarchical mock-up is 1.6$\times$ faster than the default. For \rsb at
\qty{10}{\byte} per block, the RS mock-up gives a 1.7$\times$ speedup. The large gains of the \scan
mock-ups reflect \ompi's linear default algorithm, which we discuss in
\secref{sec:scan}.

Together, these comparisons show that \syncoll achieves speedups over
both the best tested \ompi configuration and every tested guideline
mock-up in all 18 target cases on \cluster. The results illustrate how
LLM-guided synthesis can adapt established collective algorithms into
faster implementations for a specific machine.

\subsection{\scan: Performance and Correctness}
\label{sec:scan}

We examine \scan in more detail because of its large speedups over
both tuned \ompi and the guideline mock-ups.
The default \scan implementation in \ompi uses a linear chain.
\han does not implement \scan, and the tuned component provides it only
when dynamic rules are enabled. Otherwise, the basic component's linear
algorithm runs, so 1023 processes forward the full vector one after
another.

For \qty{1}{\kilo\byte}, \syncoll uses a hierarchical scan. It computes
node-local prefixes in shared memory. One process per node then performs
a recursive-doubling exclusive scan of the node totals, requiring five
network rounds on 32 nodes. Each process combines its local prefix with
the prefix from preceding nodes. For \qty{100}{\mega\byte}, \syncoll
partitions the vector among local processes and runs pipelined chains
concurrently across nodes, one for each part. CMA handles local input reads and
writes the resulting prefixes directly into the receive buffers.

Against the stronger competitors in \tabref{tab:results}, \syncoll is
3.11$\times$ faster than the hierarchical mock-up for small messages and
17.28$\times$ faster than tuned \ompi's recursive doubling for large
messages.

For the large \scan, the network is not the limiting resource. Each node
after the first must receive a \qty{100}{\mega\byte} prefix vector, which
takes at least \qty{4}{\milli\second} over its two interfaces at
\qty{25}{\giga\byte\per\second} per direction. Writing the
$32\times{}$\qty{100}{\mega\byte} of results per node takes approximately
\qty{24}{\milli\second} at the measured write bandwidth of
\qty{133}{\giga\byte\per\second}. The remaining time of the measured
\qty{112.3}{\milli\second} comes from reading the inputs, computing the
local prefixes, intermediate copies, and pipeline dependencies.

\textbf{Correctness checks.} The validation suite compares the result byte by byte with
\ompi's \scan on all 1024 processes in 22 cases, including integer and
double sums. In these cases, every process receives a different prefix, so
a missing or misplaced contribution would typically change the result. \syncoll
passes the \mpich test \texttt{scantst}.

\subsection{Model-Guided \allreduce Search}
\label{sec:roofline}

The comparisons above show that \syncoll is faster than the tested
baselines, but not how much room for improvement remains. To estimate this
room, we repeated the \allreduce search on \cluster against a
performance model, with the same agent and model, using
\mpifn{MPI\_DOUBLE} and \mpifn{MPI\_SUM} at \qty{1000}{\byte} and
\qty{100}{\mega\byte}.
The agent wrote new implementation, benchmarking, and validation code
without using \syncoll, \repro, the \pgmpi mock-ups, or raw \psm endpoints.
The agent already knew the first run's results and machine notes.
Comparisons with the times of \syncoll must take the different data type
and reduction operation into account.

The agent had already produced a first set of implementations when we
requested this Roofline-like model. From then on, the model guided the
search.

This simple model estimates the run-time as
$T(m)=\max\{T_\mathrm{lat},\, m\cdot\max(t_\mathrm{mem},t_\mathrm{net},t_\mathrm{cmp})\}$
from microbenchmarks on the 32 nodes, using the slowest node for node-local
values. We measure the bandwidth terms at \qty{100}{\mega\byte}. The memory
term is the time for all 32 processes of a node to read their inputs and
write their results, \qty{39.26}{\milli\second} with the faster of two
measured copy strategies. The network term is the time to send and receive
$2(N-1)m/N$ bytes per node at the measured
\qty{22.56}{\giga\byte\per\second} per direction,
\qty{8.59}{\milli\second}. The local additions take
\qty{3.66}{\milli\second}. For small messages, $T_\mathrm{lat}$ assumes ten
rounds with one partner each: four within a socket, one between the
sockets, and five between nodes. Each round costs the measured one-way time
of \qty{1000}{\byte} plus one local reduction, which gives
\qty{10.37}{\micro\second}. The model is therefore an optimistic estimate, not
a proven lower bound. It assumes complete overlap of memory, network, and
compute work, and an exchange with several partners per round can be faster
than $T_\mathrm{lat}$.

\begin{figure}[t]
\centering
\begin{tikzpicture}
\begin{axis}[
  width=0.62\columnwidth, height=0.36\columnwidth,
  xmode=log, ymode=log, xmin=100, xmax=1e9, ymin=1e-3, ymax=1e3,
  xlabel={message size $m$ per process [B]},
  ylabel={execution time $T$ [ms]},
  tick label style={font=\scriptsize}, label style={font=\footnotesize},
  legend style={font=\scriptsize, draw=none, fill=white, fill opacity=0.85, text opacity=1, at={(0.02,0.98)}, anchor=north west},
  legend cell align=left]
\addplot[black, thick] coordinates {(100,0.01037) (26413,0.01037) (1e9,392.6)};
\addlegendentry{model estimate}
\addplot[only marks, mark=square*, mark size=1.8pt, color=black!45] coordinates {(1000,0.06537) (1e8,396.22)};
\addlegendentry{\ompi default}
\addplot[only marks, mark=triangle*, mark size=2.2pt, color=orange!80!black] coordinates {(1000,0.03882) (1e8,228.91)};
\addlegendentry{\ompi tuned}
\addplot[only marks, mark=*, mark size=2pt, color=blue!70!black] coordinates {(1000,0.01579) (1e8,59.17)};
\addlegendentry{synthesized}
\addplot[black!50, dotted, domain=100:1e9, samples=2, forget plot] {8.59e-8*x};
\addplot[black!50, dashdotted, domain=100:1e9, samples=2, forget plot] {3.66e-8*x};
\node[font=\scriptsize, text=black!60, anchor=south east] at (axis cs:3e7,2.577) {network};
\node[font=\scriptsize, text=black!60, anchor=north west] at (axis cs:3e7,1.098) {compute};
\node[font=\scriptsize, text=black!60, anchor=south east] at (axis cs:1e6,0.3926) {memory};
\node[font=\scriptsize, text=black!60, anchor=north] at (axis cs:2000,0.01037) {latency};
\end{axis}
\end{tikzpicture}
\caption{Second run: \allreduce on \cluster (32$\times$32 processes,
\mpifn{MPI\_DOUBLE}, \mpifn{MPI\_SUM}) with a microbenchmark-derived
performance model. Points are medians of three run medians. One of the
three small-message runs of the synthesized implementation took about twice
as long, for a reason we could not establish.
Lower execution time is better. The curve
extrapolates the latency estimate at
\qty{1000}{\byte} and the bandwidth estimates at \qty{100}{\mega\byte}.
It is an optimistic estimate, not a proven lower bound.}
\label{fig:roofline}

\Description{Log-log chart of Allreduce execution time against message
size. The synthesized implementation is faster than default and tuned
Open MPI at both measured sizes and takes about one and a half times the
optimistic model estimate. The model curve is not a proven lower bound.}

\end{figure}
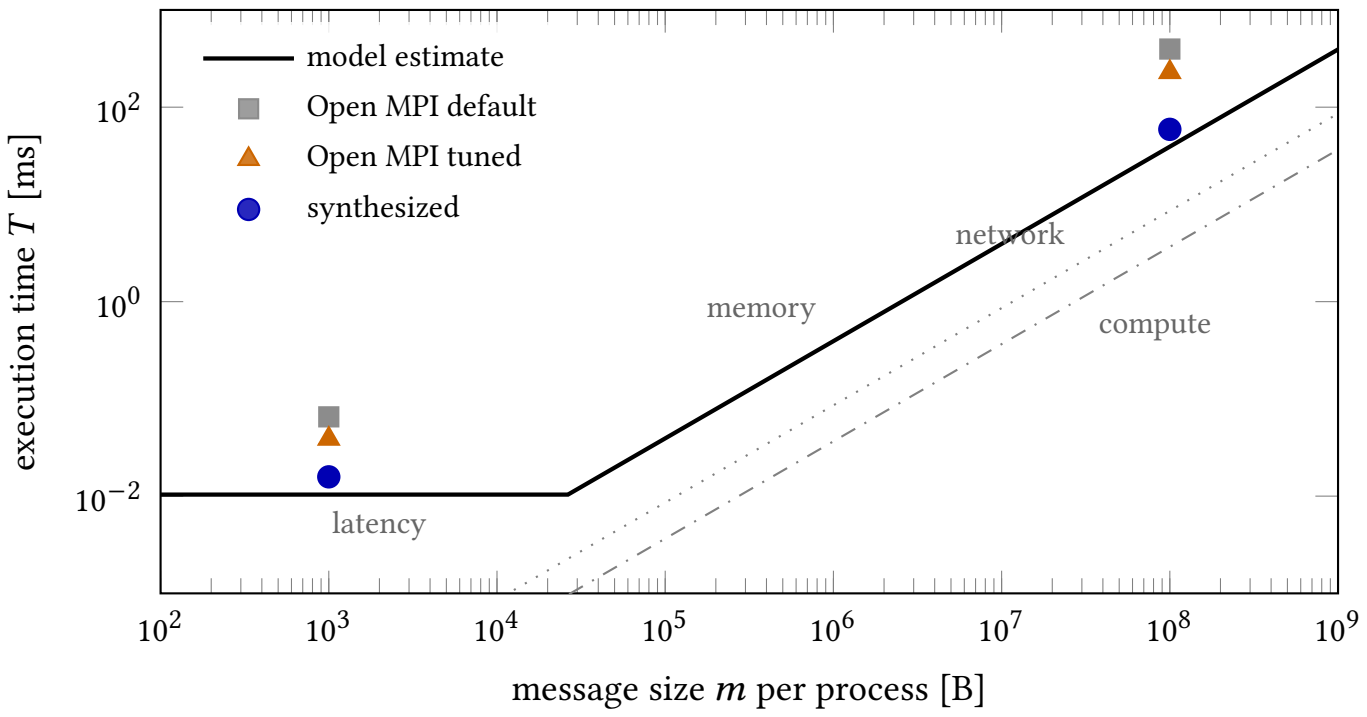

\figref{fig:roofline} compares the second construction with the model
estimate and with default and tuned \ompi. At both sizes, the synthesized
implementation reaches 66\,\% of the optimistic estimate, i.e., it takes
about 1.5 times the estimated time. Tuned \ompi reaches only 27\,\% for
small and 17\,\% for large messages. The synthesized implementation thus
comes very close to the estimate, especially compared with the tuned
library.

Although the agent wrote new code, it arrived at the same two-level
structure as \syncoll. For large messages, the processes of each socket
first reduce their inputs with CMA. All processes then exchange their parts
between the nodes concurrently, and each node finally distributes the
result to its processes. For small messages, the processes reduce in shared
memory, and leaders exchange the node results in three radix-4 rounds. The
two runs differ mainly in details, e.g., the second run uses two leaders
per node instead of one.

Measured against the estimate, about one third of the synthesized time
remains as potential for improvement. Profiles show where this potential
lies. For large messages, the node-local reduction and the result
distribution each take about \qty{8}{\milli\second} longer than a pure
memory stream over the same data. For small messages, the inter-node
exchange takes about \qty{10}{\micro\second}, almost as long as the same
exchange with one process per node, so the remaining potential lies in the
node-local work.

\subsection{Transfer to \lumi and Measurements at Untuned Sizes}
\label{sec:lumi}

The experiments on \lumi address three questions. Can the
implementations synthesized for \cluster be reused on a machine with a
different node architecture and network? How much must they be adapted to
remain efficient? Finally, how much can such implementations gain over a
production library that is tuned for the machine, here \cray? To answer
these questions, the agent ported the final \cluster versions of
\allreduce, \bcast, and \alltoall, starting from their parameters.

\textbf{Reuse and adaptation.} As \tabref{tab:lumialgo} shows, most of the
code carried over unchanged. The runtime treats each of the eight NUMA domains
of a \lumi node as a socket. The large paths of \allreduce and \bcast and
the small \bcast run with the parameters from \cluster, and retuning them
brought no gain. Two small-message paths needed a new design. The small
\allreduce now sends the node vector to all other nodes in a single round,
which suffered from incast on \cluster but is faster on \slingshot. In the
small \alltoall, every process now reads its part of a node message
directly, because the transpose by a single process became the bottleneck
at 128 processes per node. For the large \alltoall, no schedule of the
agent beat \cray. \syncoll therefore passes this size to the default MPI
library, i.e., it forwards the call unchanged to \cray. The final versions
passed the validation tests of \secref{sec:setup}, and the \mpich test
suite gives the same verdicts with and without \syncoll.

\begin{table*}[t]
\centering
\caption{\lumi: algorithms of \syncoll compared with \cluster (medians on
$32\times128$ processes unless noted).}
\label{tab:lumialgo}
\footnotesize

\begin{tabularx}{\linewidth}{@{}ll*{3}{>{\raggedright\arraybackslash}X}@{}}

\toprule
collective & size & \cluster design & \lumi design & effect on \lumi \\
\midrule
\multirow{2}{*}{\allreduce} & \qty{1}{\kilo\byte} & radix-4 exchange of node lanes, 3 rounds & one round: the lane sends the node vector directly to all other nodes & 43.0$\to$\qty{32.1}{\micro\second} \\
 & \qty{100}{\mega\byte} & socket-aware CMA reduce-scatter, multiple lanes, Rabenseifner & unchanged, with 8 NUMA domains instead of 2 sockets & \qty{112}{\milli\second}, as with \cluster's parameters \\
\midrule
\multirow{2}{*}{\bcast} & \qty{1}{\kilo\byte} & radix-8 tree of node lanes & unchanged & \cluster's parameters best tested \\
 & \qty{100}{\mega\byte} & pipelined chains, 128 segments & unchanged & \cluster's parameters best tested \\
\midrule
\multirow{2}{*}{\alltoall} & \qty{10}{\byte} & node aggregation, one round, lane transposes the node message & no transpose: every process reads its column; node messages split into chunks & 319$\to$\qty{130}{\micro\second} on $4\times128$ \\
 & \qty{10}{\kilo\byte} & rail-aligned permutation steps (\qty{100}{\kilo\byte} on \cluster) & passed to default library & no own schedule faster than \cray \\
\bottomrule
\end{tabularx}
\end{table*}

\textbf{Gains over \cray.} \tabref{tab:lumi} compares \syncoll on
$32\times128$ processes with \cray's default and with the best guideline
mock-up. The faster of the two is in bold, and the speedup refers to it.
\syncoll is faster in five of the six cases, by 1.42$\times$ to
2.00$\times$. These gains are similar to those on \cluster for small
messages, but smaller for large messages. For the large \alltoall, \cray
already reaches about \qty{80}{\percent} of the line rate of the network
interface, which leaves little room. The mock-ups show that the production
library also leaves room for improvement: its large \allreduce is
2.1$\times$ slower than the lane mock-up built from its own operations.
\tabref{tab:lumiscale} shows that on 64 and 128 nodes, the advantage of the
large paths grows to 6.1$\times$ for \allreduce and 2.9$\times$ for \bcast,
because \syncoll keeps its run-time while \cray slows down. The small
paths, which were not tuned for this scale, lose ground at 128 nodes.

\begin{table*}[t]
\centering
\caption{\lumi, $32\times128$ processes. \cray times are medians from three
alternating pairs. Mock-up times are the better checker median with and
without \syncoll, using the benchmark's synchronization. The stronger
competitor is in bold. \syncoll time and speedup refer to this competitor:
checker medians for mock-ups, otherwise alternating pairs with the minimum
paired speedup.}
\label{tab:lumi}
\footnotesize
\setlength{\tabcolsep}{4pt}
\begin{tabular}{@{}llrlrrr@{}}
\toprule
 & & \cray & \multicolumn{2}{c}{best mock-up} & & \\
\cmidrule(lr){4-5}
collective & size & default & mock-up & time & \syncoll & speedup \\
\midrule
\multirow{2}{*}{\allreduce} & \qty{1}{\kilo\byte} & \qty{76.2}{\micro\second} & \textbf{hier} & \textbf{\qty{57.8}{\micro\second}} & \qty{32.9}{\micro\second} & 1.76$\times$ \\
 & \qty{100}{\mega\byte} & \qty{348.2}{\milli\second} & \textbf{lane} & \textbf{\qty{208.4}{\milli\second}} & \qty{113.4}{\milli\second} & 1.84$\times$ \\
\midrule
\multirow{2}{*}{\bcast} & \qty{1}{\kilo\byte} & \textbf{\qty{22.3}{\micro\second}} & hier & \qty{23.2}{\micro\second} & \qty{15.7}{\micro\second} & 1.42$\times$ \\
 & \qty{100}{\mega\byte} & \qty{149.3}{\milli\second} & \textbf{lane} & \textbf{\qty{118.1}{\milli\second}} & \qty{59.2}{\milli\second} & 2.00$\times$ \\
\midrule
\multirow{2}{*}{\alltoall} & \qty{10}{\byte} & \qty{2.44}{\milli\second} & \textbf{lane} & \textbf{\qty{2.02}{\milli\second}} & \qty{1.08}{\milli\second} & 1.88$\times$ \\
 & \qty{10}{\kilo\byte} & \qty{255.1}{\milli\second} & \textbf{Alltoallv} & \textbf{\qty{254.5}{\milli\second}} & \qty{254.0}{\milli\second} & 1.00$\times$ \\
\bottomrule
\end{tabular}
\end{table*}

\begin{table}[t]
\centering
\caption{\lumi: speedup of \syncoll over \cray (minimum over three
alternating pairs, two for \alltoall on 128 nodes) on 32, 64, and 128 nodes
with 128 processes each.}
\label{tab:lumiscale}
\footnotesize
\setlength{\tabcolsep}{4.5pt}
\begin{tabular}{@{}llrrr@{}}
\toprule
collective & size & 32 nodes & 64 nodes & 128 nodes \\
\midrule
\multirow{2}{*}{\allreduce} & \qty{1}{\kilo\byte} & 2.36$\times$ & 2.35$\times$ & 1.89$\times$ \\
 & \qty{100}{\mega\byte} & 3.03$\times$ & 4.81$\times$ & 6.10$\times$ \\
\midrule
\multirow{2}{*}{\bcast} & \qty{1}{\kilo\byte} & 1.42$\times$ & 1.69$\times$ & 1.34$\times$ \\
 & \qty{100}{\mega\byte} & 2.53$\times$ & 2.66$\times$ & 2.85$\times$ \\
\midrule
\multirow{2}{*}{\alltoall} & \qty{10}{\byte} & 2.26$\times$ & 1.84$\times$ & 1.19$\times$ \\
 & \qty{10}{\kilo\byte} & 1.00$\times$ & 1.00$\times$ & 1.00$\times$ \\
\bottomrule
\end{tabular}
\end{table}

\begin{figure*}[t]
\centering
\definecolor{llmcol}{HTML}{2A78D6}
\begin{tikzpicture}
\begin{groupplot}[
  group style={group size=2 by 1, horizontal sep=0.11\linewidth},
  scale only axis, width=0.39\linewidth, height=4.2cm,
  xmode=log, log basis x=2, xmin=32, xmax=200000000,
  ymin=0, ymax=2.05, ytick={0,0.5,1,1.5,2},
  xtick={64,1000,24576,1048576,100000000},
  xticklabels={\qty{64}{\byte},\qty{1}{\kilo\byte},\qty{24}{\kibi\byte},\qty{1}{\mebi\byte},\qty{100}{\mega\byte}},
  ymajorgrids, grid style={gray!18}, axis line style={gray!60},
  tick style={gray!60}, tick label style={font=\scriptsize},
  label style={font=\scriptsize}, title style={font=\small},
  xlabel={message size}, clip=false, axis on top,
  legend to name=lumiuntunedlegend, legend columns=3,
  legend style={draw=none, font=\scriptsize, /tikz/every even column/.append style={column sep=12pt}},
  untuned/.style={only marks, llmcol, mark=o, mark size=2pt,
    mark options={solid,fill=white}, forget plot,
    error bars/.cd,y dir=both,y explicit,error bar style={llmcol,thin}},
  target/.style={only marks, llmcol, mark=square*, mark size=2.5pt,
    mark options={solid,fill=llmcol}, forget plot,
    error bars/.cd,y dir=both,y explicit,error bar style={llmcol,thin}},
]
\nextgroupplot[title={\allreduce}, ylabel={runtime / \cray runtime}]
\fill[gray!12] (axis cs:2048,0) rectangle (axis cs:1048576,2.05);
\node[font=\scriptsize, text=gray!65!black, align=center] at
  (axis cs:46341,1.79) {forwarded to\\\cray};
\node[font=\scriptsize, text=gray!65!black] at (axis cs:256,1.96) {small path};
\node[font=\scriptsize, text=gray!65!black] at (axis cs:16777216,1.96) {large path};
\addplot[black!80,dashed,line width=0.8pt,forget plot] coordinates {(32,1) (200000000,1)};
\addplot[llmcol,thick,forget plot] coordinates
  {(64,0.54216) (768,0.43615) (1000,0.42249) (1999,0.39216) (2001,0.39093)};
\addplot[llmcol,thick,forget plot] coordinates
  {(6291456,0.92518) (50331648,0.43254) (100000000,0.44313)};
\addplot[untuned] coordinates {
  (64,0.54216) += (0,0.00744) -= (0,0.01018)
  (768,0.43615) += (0,0.00131) -= (0,0.00041)
  (1999,0.39216) += (0,0.00154) -= (0,0.00154)
  (2001,0.39093) += (0,0.00074) -= (0,0.00058)
  (6291456,0.92518) += (0,0.01859) -= (0,0.03447)
  (50331648,0.43254) += (0,0.00757) -= (0,0.00020)
};
\addplot[target] coordinates {
  (1000,0.42249) += (0,0.00544) -= (0,0.00025)
  (100000000,0.44313) += (0,0.00010) -= (0,0.00016)
};
\addlegendimage{only marks,llmcol,mark=o,mark options={fill=white},mark size=2pt}
\addlegendentry{untuned size}
\addlegendimage{only marks,llmcol,mark=square*,mark size=2.5pt}
\addlegendentry{tuning target}
\addlegendimage{black!80,dashed,line width=0.8pt}
\addlegendentry{equal runtime}

\nextgroupplot[title={\bcast},legend to name={}]
\fill[gray!12] (axis cs:16384,0) rectangle (axis cs:1048576,2.05);
\node[font=\scriptsize,text=gray!65!black,align=center] at
  (axis cs:131072,1.79) {forwarded to\\\cray};
\node[font=\scriptsize,text=gray!65!black] at (axis cs:724,1.96) {small path};
\node[font=\scriptsize,text=gray!65!black] at (axis cs:16777216,1.96) {large path};
\addplot[black!80,dashed,line width=0.8pt,forget plot] coordinates {(32,1) (200000000,1)};
\addplot[llmcol,thick,forget plot] coordinates
  {(64,0.80653) (768,0.66405) (1000,0.67987) (1999,0.63934) (2001,0.72655)};
\addplot[llmcol,thick,forget plot] coordinates
  {(6291456,1.63968) (50331648,0.39843) (100000000,0.38420)};
\addplot[untuned] coordinates {
  (64,0.80653) += (0,0.06264) -= (0,0.02606)
  (768,0.66405) += (0,0.06451) -= (0,0.01164)
  (1999,0.63934) += (0,0.06029) -= (0,0.02295)
  (2001,0.72655) += (0,0.00583) -= (0,0.00138)
  (6291456,1.63968) += (0,0.01272) -= (0,0.04589)
  (50331648,0.39843) += (0,0.00877) -= (0,0.00141)
};
\addplot[target] coordinates {
  (1000,0.67987) += (0,0.04558) -= (0,0.03082)
  (100000000,0.38420) += (0,0.00181) -= (0,0.00014)
};
\node[font=\scriptsize,align=center,fill=white,inner sep=1pt]
  (regression) at (axis cs:9000000,1.29) {\qty{6}{\mebi\byte}: 1.6$\times$ slower};
\draw[gray!70!black,->] (regression.north) -- (axis cs:6291456,1.63968);
\end{groupplot}
\end{tikzpicture}

\smallskip
\pgfplotslegendfromname{lumiuntunedlegend}
\caption{Performance beyond the tuning sizes on \lumi ($32\times128$
processes), using frozen implementations. Runtime ratios below 1 indicate
faster execution than default \cray. The message-size axis is logarithmic
and the ratio axis is linear. Squares mark the two tuning targets, and
circles mark untuned sizes. Points show median paired runtime ratios, with
error bars spanning the three pairs. Gray regions mark calls forwarded
unchanged to \cray, for which no ratios are plotted. The \bcast regression at \qty{6}{\mebi\byte} shows that
the gains do not extend uniformly to untuned sizes.}
\label{fig:lumisizes}
\Description{Two plots show runtime ratios for synthesized Allreduce and
Broadcast implementations at tuning targets and untuned sizes. The ratio
axis is linear with an equal-runtime line at one. Forwarded-call regions
are shaded without data points. Broadcast is 1.6 times slower at 6 MiB despite
improvements at the large tuning target.}
\end{figure*}
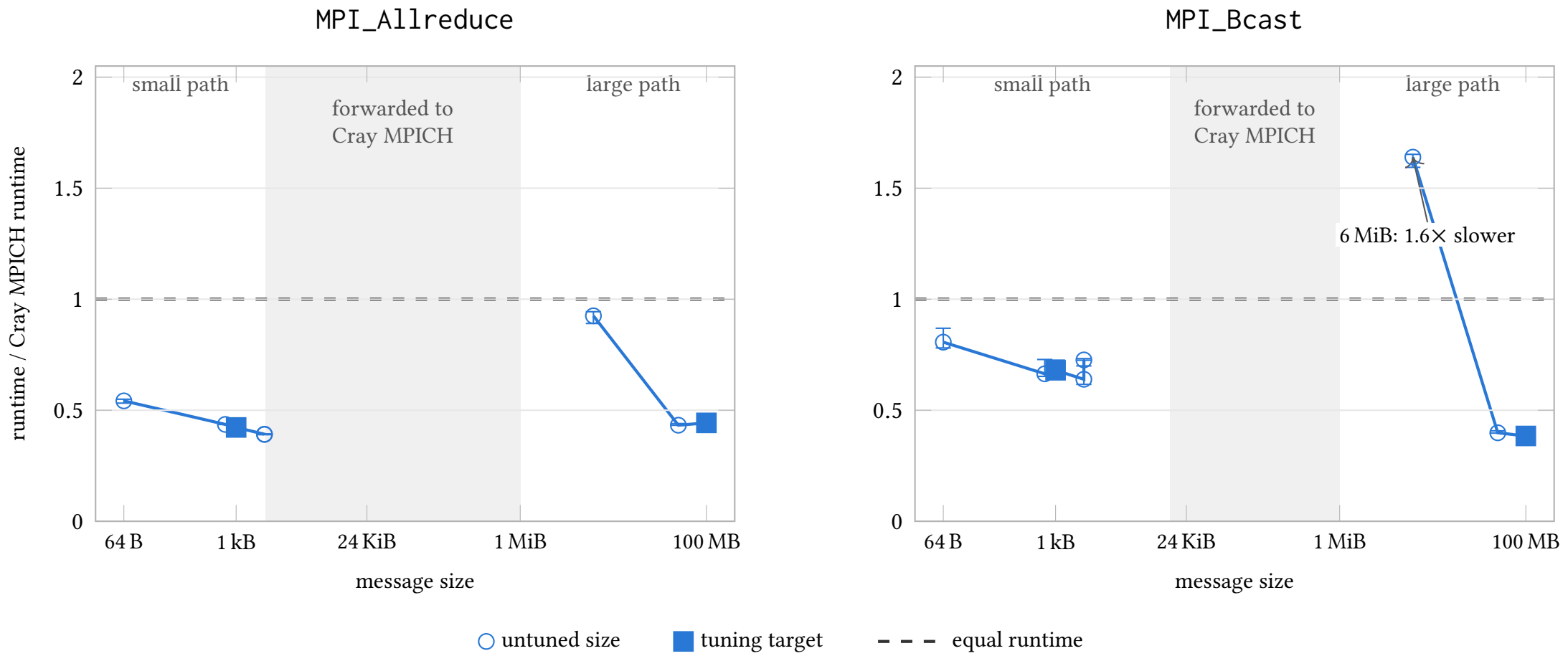

\textbf{Other message sizes.} To see how far the frozen implementations
reach beyond the two targets, we had them measured on 32 nodes of
another allocation. \allreduce and \bcast used 64, 768, 1000, 1999, and
\qty{2001}{\byte}, 24 and \qty{384}{\kibi\byte}, 6 and
\qty{48}{\mebi\byte}, and \qty{100}{\mega\byte}. \alltoall used ten sizes
from 1 to \qty{16384}{\byte} per pair. \figref{fig:lumisizes} shows the
results for \allreduce and \bcast.

Several gains extend to untuned sizes, but the sweep also shows two
limits. First, parameters chosen at \qty{100}{\mega\byte} do not fit every
large size: at \qty{6}{\mebi\byte}, \bcast is 1.6$\times$ slower than \cray.
Second, the speedups depend on the baseline. On this allocation, \cray's
large \allreduce was faster than in the final run, so the speedup drops from
3.0$\times$ to 2.3$\times$ at the same run-time of \syncoll. Calls forwarded
to \cray cost little extra for \allreduce and \bcast, but up to
\qty{8}{\percent} for \alltoall.

In summary, the implementations synthesized for \cluster can largely be
reused on \lumi. Two of the six paths needed a new design, and one was
replaced by \cray's own algorithm. The ported versions remain up to
2.0$\times$ faster than the stronger reference on 32 nodes and up to
6.1$\times$ faster than \cray on 128 nodes. Gains at untuned sizes,
however, are not guaranteed and require tuning beyond the two targets.

\subsection{Scope and Limitations}

We designed this study as a proof of concept for machine-specific
collective synthesis. We evaluate one LLM agent under human guidance and
show that this workflow can produce faster implementations. A controlled
comparison with expert-led tuning and other agents would help assess
implementation performance, tuning efficiency, and the required human
effort.

We deliberately tune one small and one large message size per collective
to examine latency- and bandwidth-dominated behavior. The results
demonstrate the potential at these targets, rather than provide a complete
selection policy for all message sizes and process counts. The \lumi
experiments show that several designs can be reused and identify where
machine-specific adaptation is needed. Extending this coverage requires
further tuning and validation outside the chosen targets.

Our baseline comparisons cover the MPI libraries and configurations
tested on the two systems. On \cluster, we compare with the best \ompi
configurations found in our tuning sweep and with the guideline
implementations. On \lumi, the library reference is \cray's default. All \lumi
measurements at the small target sizes use \repro's round-time synchronization. The
\allreduce baseline at \qty{1000}{\byte} agrees with the OSU benchmark and
a standalone loop, but we did not cross-check the other \lumi baselines.
Broader tuning searches and comparisons with other MPI implementations
would help establish where the approach is most effective.

\section{Related Work}

\textbf{Collective algorithms and their composition.}
MPI libraries implement each collective with a few classical
algorithms~\cite{ThakurRG05}, e.g., binomial trees, recursive doubling and
halving, the ring, Bruck's algorithm~\cite{BruckHKUW97}, and Rabenseifner's
reduce-scatter/allgather scheme~\cite{Rabenseifner04,PatarasukY09}, with
refinements such as arbitrary radices~\cite{RuefenachtBB17}, two-tree
algorithms~\cite{SandersST09}, and prefix algorithms for
\scan~\cite{SandersT06}. Chan et al.\ give a unifying cost
model~\cite{ChanHPG07}. For multi-core nodes, shared-memory
collectives~\cite{GrahamS08}, kernel-assisted single-copy transfers (KNEM,
CMA, XPMEM)~\cite{GoglinM13,HashmiEtAl18}, hierarchical collectives such as
\han~\cite{LuoEtAl20}, and multi-lane decompositions that use all processes of
a node for the network~\cite{TraffH20} exploit the node. \syncoll combines
these established building blocks in machine-specific implementations
constructed by the agent.

\textbf{Algorithm selection and autotuning.}
Collective tuning ranges from offline analysis~\cite{PjesivacGrbovicEtAl07}
and self-tuning at run time~\cite{FarajYL06} to machine-learned
selection~\cite{HunoldBBK20}, guideline-driven tuning~\cite{HunoldTL26}, and
online learning inside the library~\cite{HunoldS22}, also for
NCCL~\cite{SalimiBeniLCBH25}. Profiling~\cite{VardasTLH25} and process arrival
patterns~\cite{SalimiBeniCH24} inform which instances to tune and how. All of
these select among \emph{existing} implementations.

\textbf{Collective Synthesis.}
SCCL~\cite{CaiEtAl21} uses constraint solving to synthesize topology-specific
collective algorithms with latency--bandwidth trade-offs and generates GPU
implementations. TACCL~\cite{ShahEtAl23} uses communication sketches from a
designer and a profiled topology to guide routing and scheduling synthesis
for GPU collectives across multiple nodes. These systems establish that
collective synthesis goes beyond library algorithm selection. Our case study
examines an LLM agent that revises CPU MPI implementation code, including
single-copy node transfers, NUMA placement, and overlap of memory and network
phases. Measurements and correctness tests guide these changes. Our
performance comparisons use MPI library configurations and guideline mock-ups.

\textbf{LLMs and agents for performance optimization.}
Nichols et al.~\cite{NicholsEtAl24} evaluate LLMs on parallel coding tasks,
while Cui et al.~\cite{CuiEtAl25} examine HPC kernel optimization and the
correctness of the generated code. Bolet et al.~\cite{BoletEtAl25} study
performance prediction by LLMs and the role of profiling information.
These studies examine capabilities needed for performance optimization.

Coding agents can also use measurements to revise implementations.
VibeCodeHPC~\cite{HayashiEtAl25} applies this approach to HPC code, and
PerfAgent~\cite{DengEtAl26} uses profiling to guide repository-level
optimization. Marinov and Sfiligoi~\cite{MarinovS26} describe a structured
agent workflow for modernizing an MPI code.
AlphaEvolve~\cite{NovikovEtAl25} evolves programs against automated
evaluators. Redko et al.~\cite{RedkoEtAl26} examine the roles of prior
knowledge and measurement feedback in hardware-aware optimization.
Our study applies an agent to MPI collectives, where correctness concerns
the results on all processes. The measurements must also account for the
machine and process synchronization, as discussed in work on reproducible
MPI benchmarking~\cite{HunoldC16,HunoldC18b,SchuchartHB23,HoeflerB15}.

\section{Conclusions}

We have shown that a human-guided LLM agent can synthesize faster MPI
collective implementations for a given machine. Using established
algorithms as building blocks, the agent constructed, validated, and
measured \syncoll under fixed benchmark commands. It changed how
processes divide node-local work, move data within nodes, and schedule
inter-node communication. These implementation choices extend tuning
beyond selecting an algorithm and its exposed parameters.

On \cluster, \syncoll outperformed default \ompi, the best tested \ompi
configurations, and every tested \pgmpi guideline implementation for all
nine collectives at both target sizes. Against the faster of tuned
\ompi and the best guideline implementation, the unweighted geometric
mean speedup was 2.55$\times$, with a minimum of 1.16$\times$.
Large-message \allreduce and \scan achieved speedups of 3.96$\times$
and 17.28$\times$, respectively. The model-guided \allreduce search showed how
performance estimates and profiling can direct the agent toward
remaining costs, particularly node-local reduction and result
distribution.

The port to LUMI's CPU partition showed that these implementations can
serve as starting points for another architecture. The large-message
\allreduce and \bcast designs carried over and remained faster than
\cray's default up to 128 nodes. The agent redesigned two small-message
paths and retained \cray for large-message \alltoall. These results
demonstrate reuse and adaptation, while the measurements at untuned
sizes identify where further tuning is needed.

Extending synthesis across message and communicator sizes is the next
step toward broader coverage. The central result of this proof-of-concept
study is that LLM-guided tuning can construct machine-specific
implementations from established algorithms and achieve gains beyond
the tested library configurations and guideline decompositions.

\section*{Disclosure of AI Use}
We conceived the study, defined the research questions and
experimental methodology, and directed the implementation and evaluation.
We critically reviewed the experimental results, checked technical
statements against the evidence, and repeatedly revised the manuscript for
accuracy, clarity, and consistency. We take responsibility for the
final content.

\claudecode (Anthropic), running the model \opus, generated \syncoll,
its validation suite, the benchmark and tuning scripts, and the diagnostic
programs. Under our direction, the agent executed the experiments
on both machines and produced initial analyses, which we reviewed
and questioned throughout the study, as described in \secref{sec:llm}. We prepared the text, figures, and tables
with the support of \claudecode, \codex, and \chatgpt (OpenAI).

\section*{Acknowledgment}
We acknowledge EuroHPC Joint Undertaking for awarding us access to \lumi at
CSC, Finland.

\clearpage
\bibliographystyle{ACM-Reference-Format}

\bibliography{references}

\end{document}